\documentclass[preprint,showpacs,preprintnumbers,amsmath,amssymb] {revtex4}

\usepackage{graphicx}
\usepackage{dcolumn}
\usepackage{bm}
\usepackage{color}
\usepackage{ulem}
\usepackage{subfig}

\begin{document}


\title{On the Debye Screening and Bremsstrahlung Radiation in Intense Laser-Material Interaction with Relativistic and Non-relativistic Cases} 
\author{Rishi R. Pandit$^1$\footnote{ Electronic address: {rishi.pandit@benedict.edu}}, Paris Gibson$^2$, Javontae Pinder$^2$, Mathew Ihemesie$^2$, Edward Ackad$^4$}
\affiliation{$^1$ Department of Chemistry, Physics and Environmental Health Science, Benedict College, Columbia, SC, 29204, USA} 
\affiliation{$^2$ Department of Engineering and Computer Science, Benedict College, Columbia, SC, 29204, USA}  
\affiliation{$^4$ Department of physics, Southern Illinois University Edwardsville, Edwardsville, IL 62026, USA.}

\date{\today}

\begin{abstract}
 Many theoretical investigations have been carried out in the past few decades on the screening effects on the electronic structure of atoms and their collision processes due to the importance of Coulomb interaction screening in laser material interaction. In laser-matter interactions energetic electrons undergo scattering, both from atoms and ions, they emit bremsstrahlung radiation. Here, for the first time we derived radiation cross-section and radiation power via bremsstrahlung for screened Coulomb potential which is also known as Debye-shielding potential (which depends on Debye length) for both non-relativistic and relativistic case using scattering theory and implemented in a code. Then we compared those results with that of pure Coulomb potential and soft-core potential. High Z targets are also simulated. The Debye shielding potential reaches the Coulomb result asymptotically. The ratio of the radiation cross section via bremsstrahlung using the Debye shielding potential to the radiation cross section via bremsstrahlung using the Coulomb potential for high Z-targets saturates faster than that of low Z-targets. As atomic number increaser radiation cross-section for all potentials increases. These results help to provide correct information about the amount of bremsstrahlung power reduction due to Debye screening effect for different targets. 
\end{abstract}

\maketitle

\section{INTRODUCTION}
The study of Coulomb interaction screening in plasma environments is one of the major subjects in plasma physics \cite{Weisheit,Scheibner,Nguyen,Whitten,Rouse,Margenau}. This phenomenon arises from the collective effect of correlated interactions among many-particles in plasmas \cite{Salzmann,Murillo,Hansen}. It influences both the spectral characteristics of atoms and their collision dynamics.The densities $(n)$ and temperatures $(T)$ in plasmas span the ranges $n \sim 10^{15}-10^{18}\ cm^{-3}$, $T \sim 0.5-5\ eV$ (stellar atmospheres), $n \sim 10^{19}-10^{21}\ cm^{-3}$, $T \sim 50-300\ eV$ (laser produced plasmas) and $n \sim 10^{22}-10^{26}\ cm^{-3}$, $T \sim 0.5-10\ keV$ (inertial confinement fusion plasmas).

The advent of high-intensity, ultrashort pulse lasers has spurred significant advancements in the study of ultrafast laser-matter interactions. The bremsstrahlung refers to the electromagnetic radiation emitted when a charged particle, such as electron, accelerates or decelerates due to deflection (scattering) by another charged particle. Bremsstrahlung radiation from plasmas has been extensively researched, serving as a critical diagnostic tool. It has been employed, for instance, to analyze hot electron populations in inertial confinement fusion experiments \cite{Lindl,Doppner}, to gather insights into star formation in starburst galaxies \cite{Ghisellini,Thronson}, and to determine radiation emperatures in discharges \cite{Bekefi}. The production of bremsstrahlung radiation in intense laser produced plasmas has been reported in numerous studies \cite{Fontaine,Sentoku99,Beg,Zulick,Galy,Meadowcroft,Scott2013,Schnurer,Sawada,Kmetec,Pandit2012,Barrington,Rpandit2017,Chen,Courtois,Hatchett,RiPandit2018,RiPandit2019, Moll,Pandit2017}. 

Electron bremsstrahlung radiation has received much attention because of its applications as explained above. However, most of the literature has dealt with electron-nucleus bremsstrahlung radiation rather than electron-atom bremsstrahlung. The screening effects of the bound electrons in the target atom have already been investigated for extreme relativistic bremsstrahlung processes \cite{Bethe,Heitler}. A simple estimation of the atomic screening effects on the electron-atom bremsstrahlung process in the nonrelativistic limit has presented by using nonrelativistic Bethe-Heitler equation and Thomas-Fermi model \cite{Jung}. Ref.\cite{Pandit2018} compare the effect of soft-core potentials and Coulombic potentials on bremsstrahlung during laser matter interaction in non relativistic case.

In this paper, we present, for the first time, a simple analytic expression for the estimation of the atomic screening on the electron-atom bremsstrahlung process by deriving radiation cross-section and radiation power of bremsstrahlung produced by electrons in laser-matter interactions using scattering theory and compare it with that of electron-nucleus bremsstrahlung radiation using scattering theory for both non-relativistic and non-relativistic cases. We also compare the results with bremsstrahlung radiation produced by soft-core potentials. In the next section, the radiation cross-section and the radiation power via bremsstrahlung are derived. In section three, emission calculations are discussed. In section four, we present our results and discussion. Finally, we end with the conclusions.

\section{THEORY}

The plasmas created by laser irradiation of solids, met in the inertial confinement fusion research or in the stellar interiors, are in the weakly coupled plasmas with relatively high temperatures and low densities. For those plasmas the potential energy is relatively small compared to the kinetic energy and long-range self-consistent interactions (described by the Poisson equation) dominate over short-range two-particle interactions (collisions). The complete screened Coulomb potential in a more general way is \cite{Rouse 1964,Margenau,Chang,Janev}

\[
 V(r) = 
  \begin{cases} 
   z_1 z_2 e^2({1 \over r} - {1 \over {\lambda_e+D_A}})  & \text{if } r \leq D_A \\
    z_1 z_2 e^2{\lambda_e \over {\lambda_e+D_A}}{1 \over r}  e^{-{{r-D_A}\over \lambda_e}}     & \text{if } r \geq D_A
  \end{cases}
\]
where $ z_1e$ and $z_2e$ are the charges of electrons and ions or nuclear charge respectively, $ {\lambda_e} = \sqrt{\left({\frac{K T}{4 \pi n e^2}}\right)}$ is the Debye length, $D_A$ is the mean minimum radius of the ion atmosphere. $K$ is Boltzmann constant, $T$ is electron temperature and $n$ is electron density and  $e$ is charge of electron. All physical parameters are in cgs unit. $D_A$ defines the ion sphere radius that the potential outside the ion sphere is screened by the plasmas and $D_A < r$.  In the limit when $D_A \to 0$,

\begin{equation}
{ V(r) }  =  {\frac{ z_1 z_2 e^2 }{r}} \  \exp\left({ - \frac{r}{\lambda_e}}\right).
\end{equation}

The electric field is the negative potential gradient. So,
the electric field including screening effect is

\begin{equation}
{ E(r) }  =  {\frac{ z_1 z_2 e^2 }{r \lambda_e}} \  \exp\left({ - \frac{r}{\lambda_e}}\right) + {\frac{ z_1 z_2 e^2 }{r ^2}} \  \exp\left({ - \frac{r}{\lambda_e}}\right)
\end{equation}

From a rough fit to the Thomas-Fermi atomic potential, Debye length is \cite{Jackson1999}

\begin{equation}
{ \lambda_e }  \approx  {1.4\ \lambda_0 \ z_2^{-1/3}} .
\end{equation}

As Debye length tends to infinity, Debye shielding potential goes to Coulomb potential,
\begin{equation}
{ E(r) }  =  {\frac{ z_1 z_2 e^2 }{r ^2}} .
\end{equation}

The soft-core potential, removes singularity in coulomb potential, is given by the expression \cite{Pandit2018}
\begin{equation}\label{potential_def}
{ V(r) }  =  {\frac{ z_1 z_2 e^2 }{r}} \  erf\left({{{  \frac{r}{\sqrt{2} w} }}}\right)  , 
\end{equation}
where $ z_1e$ and $z_2e$ are the charges of electrons and ions respectively, ${erf}$ is the error function, and $\omega' $ is the width parameter which is related to the potential depth, $D$, by 
\begin{equation}
{{\omega'} = {\frac{z_2 e}{D}} \sqrt{ \frac{2}{\pi} }} .
\end{equation}

The electric field is the negative potential gradient. So, the particle electric field with soft-core potential is \cite{Pandit2018}
\begin{equation}\label{Efield}
{ \bf E_s \ }  =  ({{ z_1 z_2 e^2 }\over\ {r^2}} \  erf\left({{{{r D \sqrt{\pi}} \over\ {2 z_2 e}}}}\right) - {z_1 e D \over r } \exp({-{\pi r^2 D^2 \over 4 z_2^2 e^2}})) \ {\hat {\bf {r}}}.
\end{equation}
This is the particle electric field.

\begin{figure}[htbp]
\begin{center}
\includegraphics[width= 12.0cm]{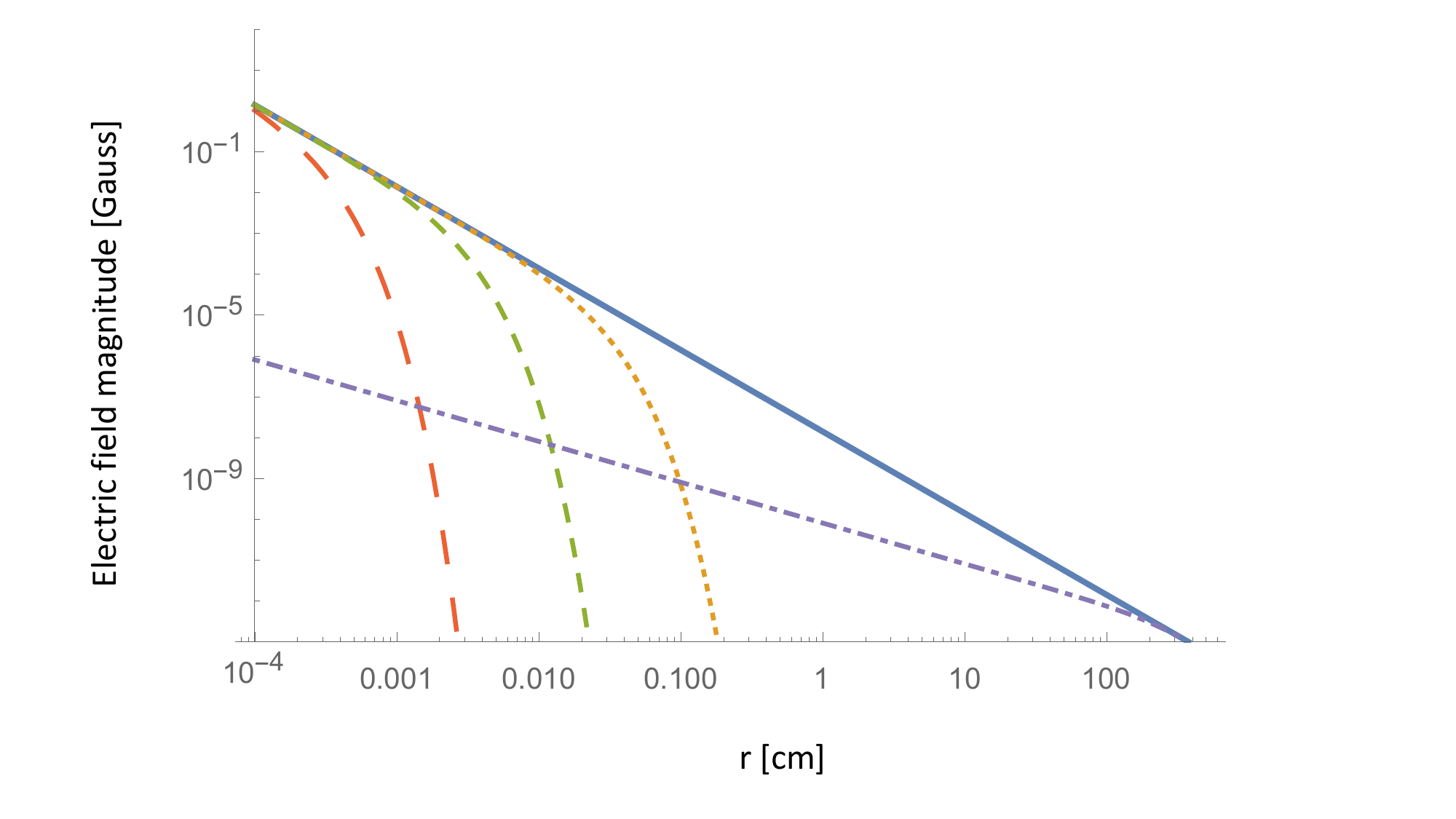}
\caption{The magnitude of electric fields (Eq. (2), Eq. (4) and Eq. (6)) are plotted against the distance (r) for copper. The solid line represent the magnitude of electric field for Coulomb potential. Dotted, Dashing[Medium], Dashing[Large] lines represent the magnitude of electric field for Debye shielding potential for Debye lengths ($\lambda_0$)$\ $ $10^{-2}$ cm, $10^{-3}$ cm, $10^{-4}$ cm respectively. DotDashed line represents the magnitude of electric field for soft-core potential for potential depth (D) 50 eV.}
\label{fig1_intensity_scaling}
\end{center}
\end{figure}

Fig. (1) shows the plot of the magnitude of electric fields (Eq. (2), Eq. (4), and Eq. (6))  against the distance (r) for copper. The solid line represent the magnitude of electric field for Coulomb potential. Dotted, Dashing[Medium], Dashing[Large] lines represent the magnitude of electric field for Debye shielding potential for Debye lengths ($\lambda_0$)$\ $ $10^{-2}$ cm, $10^{-3}$ cm, $10^{-4}$ cm respectively. DotDashed line represents the magnitude of electric field for soft-core potential for potential depth (D) 50 eV. We see that as distance r increases both magnitude of electric fields decreases but the magnitude of electric field for Debye shielding potential decreases exponentially. One interesting fact we see in this graph is that as distance increase magnitude of electric field due to soft-core potential and coulomb potential becomes closer and at about 200 cm and above both are equal.

 For non-relativistic case, for a spherical symmetric scatterer we obtain the standard form of the Born approximation for the scattering amplitude,
\begin{equation}\label{spherical_sym}
f(\theta) = -\frac{2\mu}{q \hbar^2}\int_0^\infty r\,V(r) \sin(qr)dr.
\end{equation}

Where $\mu$ is the reduce mass, $V(r)$ is the potential, $\hbar$ is the planck's constant, $ q = | k_0 - k| = {\sqrt{k_0^2+k^2-2 k_0 k \cos{\theta}} }$, $\hbar q$ is the momentum transfer, $\hbar k_0$ is the linear momentum of the incident particle and $\hbar k$ is the linear momentum of the scattered particle. Here it is noted that there is no limitation placed on $\theta$.

Substituting the value of $V(r)$ from eq. (1) to eq. (2) and integrating, we get the scattering amplitude for Debye shielding potential

\begin{equation}
f_d(\theta) = -\frac{2\mu {{ z_1 z_2 e^2 }} }{ \hbar^2} {{\lambda_e^2 \over (1+ \lambda_e^2 q^2)}}
\end{equation}

The scattering amplitude for  Coulombic potential is

\begin{equation}
f_c(q) = -\frac{2\mu {{ z_1 z_2 e^2 }} }{q^2 \hbar^2} 
\end{equation}

Using the Debye shielding potential model, the differential cross-section is the square of scattering amplitude, 
\begin{equation}\label{diffX}
{ \ {d{\sigma }\over\ d{\Omega \ }}}   =   \left({{2\mu z_1 z_2 e^2}\over\ {\hbar^2}}\right)^2 {{\lambda_e^4 \over (1+ \lambda_e^2 q^2)^2}}
\end{equation}

Eq.~(\ref{diffX}) can be expressed as a cross section of scattering per unit interval in momentum transfer $Q$,
\begin{equation}
{ \ {d{\sigma }\over\ d{Q \ }}}   =   \left({{8 \pi \mu^2 z_1^2 z_2^2 e^4}\over\ {\hbar^2 k k_0}}\right) {Q \lambda_e^4 \over (\hbar^2 + Q^2 \lambda_e^2)^2} ,
\end{equation}
where $Q= \hbar q $,  $ Q^2 = \hbar^2({k_0^2+k^2-2 k_0 k \cos{\theta}})  $, $ 2 Q dQ = 2 \hbar^2 k_0 k \sin(\theta) d\theta $, $ d\Omega = \sin(\theta) d\theta d\phi  = - Q\ dQ \ d\phi/(\hbar^2 k_0 k )$. 

In a Coulomb collision with momentum transfer Q the incident particle is accelerated and emits radiation. The differential radiation cross section is defined as \cite{Jackson1999},

\begin{equation}
 \frac{ d^2\chi }{ d\omega dQ  }  =  \frac{ dI(\omega,Q)}{ d\omega} \cdot  \frac{d\sigma } {dQ},
\end{equation}

\noindent where, $ dI(\omega,Q)/ d\omega$ is the energy radiated per unit frequency interval in a collision with momentum transfer Q. The low-frequency radiation spectrum is given by

\begin{equation}
{\lim_{\omega \to 0} {dI \over d\omega}} = {{2} \over {3 \pi}} {{z_1^2 e^2 Q^2} \over {\mu^2 c^3}}.
\end{equation}

The radiation cross section integrated over momentum transfer with a Debye shielding potential is 

\begin{equation}
{ \ d\chi_d\over\ d\omega \ } = {16\over\ 3}{ \ z_1^4 z_2^2 e^6\over\ {c^3 \hbar^2 k k_0} \  } \int_{Q_{min}}^{Q_{max}}{\ {{{Q^3 \lambda_e^4 \over (\hbar^2 + Q^2 \lambda_e^2)^2}} dQ}} ,
\end{equation}

\noindent or

\begin{eqnarray}\label{diffXdebye}
{ \ d\chi_d\over\ d\omega \ }&  =  & {8\over\ 3} {\left({{ \ z_1^4 z_2^2 e^6\over\ {c^3 \hbar^2 k k_0}} }\right)}   \nonumber \\ &
& {\left[{ \hbar^2 \over (\hbar^2 + Q_{max}^2 \lambda_e^2)} + {{\ln(Q_{max}^2 + {\hbar^2 \over \lambda_e^2})}} - { \hbar^2 \over (\hbar^2 + Q_{min}^2 \lambda_e^2)} - {{\ln(Q_{min}^2 + {\hbar^2 \over \lambda_e^2})}} \right]}.
\end{eqnarray}
$ Q_{max}$ and $ Q_{min}$ are maximum and minimum values of momentum transfers.  ${ \ d\chi_d\over\ d\omega \ }$ has dimensions of (area $\times$ energy/frequency). The values of $ Q_{max}$ and $ Q_{min}$ are \cite{Jackson1999},

\begin{eqnarray}
{Q_{min}} &=& {2 \hbar \ \omega \over v}, \\
{Q_{max}} &=& {2  \over v} \left( {\sqrt{E} + \sqrt{E - \hbar \omega}}\right)^2,
\end{eqnarray}

where $E$ and $v$ are energy and velocity of the electron, $\hbar\omega$ is the radiated energy.

The radiation cross section via bremsstrahlung using the Coulomb potential is  \cite{Jackson1999},

\begin{equation}\label{diffXcoul}
{ \ d\chi_c\over\ d\omega \ } = {16\over\ 3}{ \ z_1^4 z_2^2 e^6\over\ {c^3 \hbar^2 k k_0} \  } {\ln{\left(Q_{max}\over Q_{min}\right)}} ,
\end{equation}
${ \ d\chi_c\over\ d\omega \ }$ has dimensions of (area $\times$ energy/frequency). As $ \lambda_e \to \infty$ eq. (10) reduces to eq. (13) i.e. The radiation cross section via bremsstrahlung using the Debye shielding potential is reduces the radiation cross section via bremsstrahlung using the pure Coulomb potential when debye length goes to infinity.

The ratio of the radiation cross section via bremsstrahlung using the Debye shielding  potential to the radiation cross section via bremsstrahlung using the Coulomb potential is 

\begin{equation}
{{ \ d\chi_d / d\omega \ }\over{ \ d\chi_c / d\omega \ }} =
{1\over\ 2}{\left[{ \hbar^2 \over (\hbar^2 + Q_{max}^2 \lambda_e^2)} + {{\ln(Q_{max}^2 + {\hbar^2 \over \lambda_e^2})}} - { \hbar^2 \over (\hbar^2 + Q_{min}^2 \lambda_e^2)} - {{\ln(Q_{min}^2 + {\hbar^2 \over \lambda_e^2})}} \right]} / \ {\ln{\left(Q_{max}\over Q_{min}\right)}} ,
\end{equation}

The approximate value of $\hbar/ \lambda_e$ is \cite{Jackson1999}

\begin{equation}
 {\hbar \over \lambda_e} \simeq {z_2^{1/3}\over\ 192} \ m \ v
 \end{equation} 

where, m is the mass of electron and v is velocity of electron. The actual value is

\begin{equation}
 {\hbar \over \lambda_e} = 2\ \hbar\ e \sqrt{\left({\frac{\pi n}{K T}}\right)}
 \end{equation} 

The radiation cross section integrated over momentum transfer with a soft-core potential is  \cite{Pandit2018}

\begin{equation}\label{diffXres}
{ \ d\chi_s\over\ d\omega\ } = {8\over\ 3}{ \ z_1^4 z_2^2 e^6\over\ {c^3 \hbar^2 k k_0} \  } {\left[{ Ei(-\omega'^2 Q_{max}^2/\hbar^2)} - {{ Ei(-\omega'^2 Q_{min}^2/\hbar^2)}}\right]} ,
\end{equation}

where $Ei $ is the exponential integral.

The total energy of the bremsstrahlung radiation is the product of the radiation cross section, the number density of ions, and the velocity of light. The power of the bremsstrahlung radiation for Debye shielding potential is  
\begin{equation}
  {P_d(\omega)} = {d\chi_d \over\ d\hbar\omega} \cdot n_i \cdot c \cdot \hbar\omega 
 \end{equation} 
 \begin{eqnarray}\label{powereq}
   {P_d(\omega)} & = & {8\over\ 3} \left({ ni \ z_1^4 z_2^2 e^6 \omega \over\ {c^2 \hbar^2 k k_0}}\right) \nonumber \\ &
  & {\left[{ \hbar^2 \over (\hbar^2 + Q_{max}^2 \lambda_e^2)} + {{\ln(Q_{max}^2 + {\hbar^2 \over \lambda_e^2})}- { \hbar^2 \over (\hbar^2 + Q_{min}^2 \lambda_e^2)} - {{\ln(Q_{min}^2 + {\hbar^2 \over \lambda_e^2})}}} \right]},
\end{eqnarray}
while the power of the bremsstrahlung radiation for Coulomb potential is  
\begin{equation}\label{powereqCoul}
  {P_c(\omega)}={d\chi_c \over\ d\hbar\omega} \cdot n_i \cdot c \cdot \hbar\omega = {16\over\ 3}{ \ n_i z_1^4 z_2^2 e^6 \omega \over\ {c^2 \hbar^2 k k_0} \  } {\ln{\left(Q_{max}\over Q_{min}\right)}}
\end{equation}
\noindent where, $ n_{i}$ is number density of ion. $P_d(\omega)$ and  $P_c(\omega)$ both has dimensions of (energy$\times$ frequency). ${ \ d\chi_d\over\ d\hbar\omega \ }$ and ${d\chi_c \over\ d\hbar\omega}$ both has dimensions of (area).

The power of the bremsstrahlung radiation for soft-core potential is \cite{Pandit2018}
\begin{equation}\label{powereq}
  {P_s(\omega)}={d\chi_s \over\ d\hbar\omega} \cdot n_i \cdot c \cdot \hbar\omega = {8\over\ 3}{ \ n_i z_1^4 z_2^2 e^6 \omega \over\ {c^2 \hbar^2 k k_0} \  } {\left[{ Ei(-\omega^2 Q_{max}^2/\hbar^2)} - {{ Ei(-\omega^2 Q_{min}^2/\hbar^2)}}\right]},
\end{equation}

Above discussion for radiation cross-sections and power radiated are for non-relativistic cases. For laser matter interaction, free electrons accelerate with the strong laser field set up in the plasma. When the magnitude of electric field is above $10^{8}$ Gauss, the velocity of the electron is close to the velocity of light and the electron becomes relativistic. After applying relativistic limit, maximum momentum transfer in relativistic case is  
\begin{equation}
{Q_{max}} = 2 M c ,
\end{equation} 
where M is the mass of electron and c is speed of light.

Minimum momentum transfer is
\begin{equation}
{Q_{min}} ={2 \hbar \ \omega \over {\gamma^3 v}} \\
\end{equation}

 \begin{center}
{\bfseries  III.  BREMSSTRAHLUNG RADIATION CALCULATION }
\end{center}

Energetic electrons produced by the interaction of an intense, short laser pulse with solid targets undergo bremsstrahlung collision with ions or atoms and emits energy.  Here we take Copper, Lead and Tungsten as a targets. The bremsstrahlung radiation produced by an electron interacting with an atom or nucleus is calculated. The electron is of mass $m$, charge $e$ interacting with copper atom by Debye shielding potential and interacting with copper nucleus with pure coulomb potential. For the relativistic case, the intensity of laser pulse is $2 \times10^{18}$~W/cm$^2$ and wavelength  is $800 \ nm$ and for non-relativistic case the intensity of laser pulse is  $10^{16}$~W/cm$^2$ with the same wavelength. The critical density of the plasma depends on the wavelength of the laser light which is  calculated by, ${n_c } = {{4 \pi^2 \epsilon_0 m c^2} \over\ {e^2 \lambda^2}},$ where $c$ is speed of light, $\lambda$ is the laser wavelength, and $\epsilon_0 $ is the permittivity of free space. The formulas of critical density, ion density, $k$, and $k_0$ are also discussed in reference \cite{Pandit2018} also. For a 800 $nm$ laser pulse the value of the critical density is $1.745 \times 10^{21}[1/{\rm cm}^3] $. To estimate the value of the radiation cross-section and the power radiated via bremsstrahlung, the ion density, $k$, and $k_0$ are needed.
The density of copper is $8.96$ $ $g/cm$^3$. The ion density is estimated from the formula, $ n_i = \rho_i /m_i = 48.33 n_c$.  This is the ion density before the expansion of the target.
 $k$ is estimated from $ k = \sqrt{{2 \mu} E \over {\hbar^2}}$ and $ k_0 = \sqrt{{2 \mu} E_0\over {\hbar^2}}$, where  $E$ is the energy of the scattered electron and $E_0$ is the initial energy of the electron. The radiation cross-section via bremsstrahlung for a Debye shielding potential is calculated using Eq.~(\ref{diffXdebye}), and for Coulomb potential it is calculated using Eq.~(\ref{diffXcoul}). The power radiated via bremsstrahlung for Debye shielding potential is  calculated using Eq.~(\ref{powereq}) and that for Coulomb potential is calculated using Eq.~(\ref{powereqCoul}). 

\begin{center}
{\bfseries  IV.  RESULTS }
\end{center}
Copper, Lead and Tungsten are taken as a targets. The laser light with intensity $10^{16}$ W/cm$^2$ and wavelength $\lambda=800$ nm irradiated on these targets for non-relativistic case. An energetic electron produced by this process interact with atom and ion. Fig. 2(a) shows the radiation cross-section via bremsstrahlung as a function of the debye length $\lambda_e$ for copper with a density of ions equal to $48.33 n_c$. The dotted line represents a coulomb potential, solid line represents a debye shielding potential and dashed line represents a soft-core potential at potential depth 50 eV.  Fig. 2(a) shows that the radiation cross-section for debye shielding potential increases rapidly with increases in potential depth up to certain value and then quickly becomes saturated (almost). The Debye shielding potential reaches the Coulomb result asymptotically. At 50 eV of potential depth value of the radiation cross-section for soft-core potential is less than that of coulomb potential. Both soft-core potential and coulomb potential do not depend on Debye length. For copper at Debye length $10^{-7}$ cm the value of radiation cross-section for Debye shielding potential is $3.5 \times 10^{-21}$ cm$^2$ and that of Coulomb potential is $5.0\times 10^{-21}$ cm$^2$ and that of soft-core potential is $4.2\times 10^{-24}$ cm$^2$. 

In Fig. 2(b) The power of the bremsstrahlung radiation for Debye shielding potential, $P_d(w)$ (Eq. 24), the power of the bremsstrahlung radiation for Coulomb potential, $P_c(w)$ (Eq. 25) and the power of the bremsstrahlung radiation for soft-core potential $P_s(w)$ (Eq. 26) are plotted with respect to frequency. The dotted line represents a coulomb potential, solid line represents a debye shielding potential at Debye length $\lambda_e = 10^{-7}$  and dashed line represents a soft-core potential at potential depth 50 eV. For copper, at frequency $10^{14}$ Hz, power radiated via Bremsstrahlung for Debye shielding potential is $6.4 \times 10^{11}$ eV/s and that of coulomb potential is $9.6 \times 10^{11}$ eV/s and that of soft-core potential is $7 \times 10^{8}$ eV/s. At 50 eV of potential depth, the value of power radiated via Bremsstrahlung for soft-core potential is less than that of coulomb potential and Debye-shielding potential at Debye length $\lambda_e = 10^{-7}$ cm.

\begin{figure}[htbp]
\begin{center}$
\begin{array}{cc}
\includegraphics[width=3.35in]{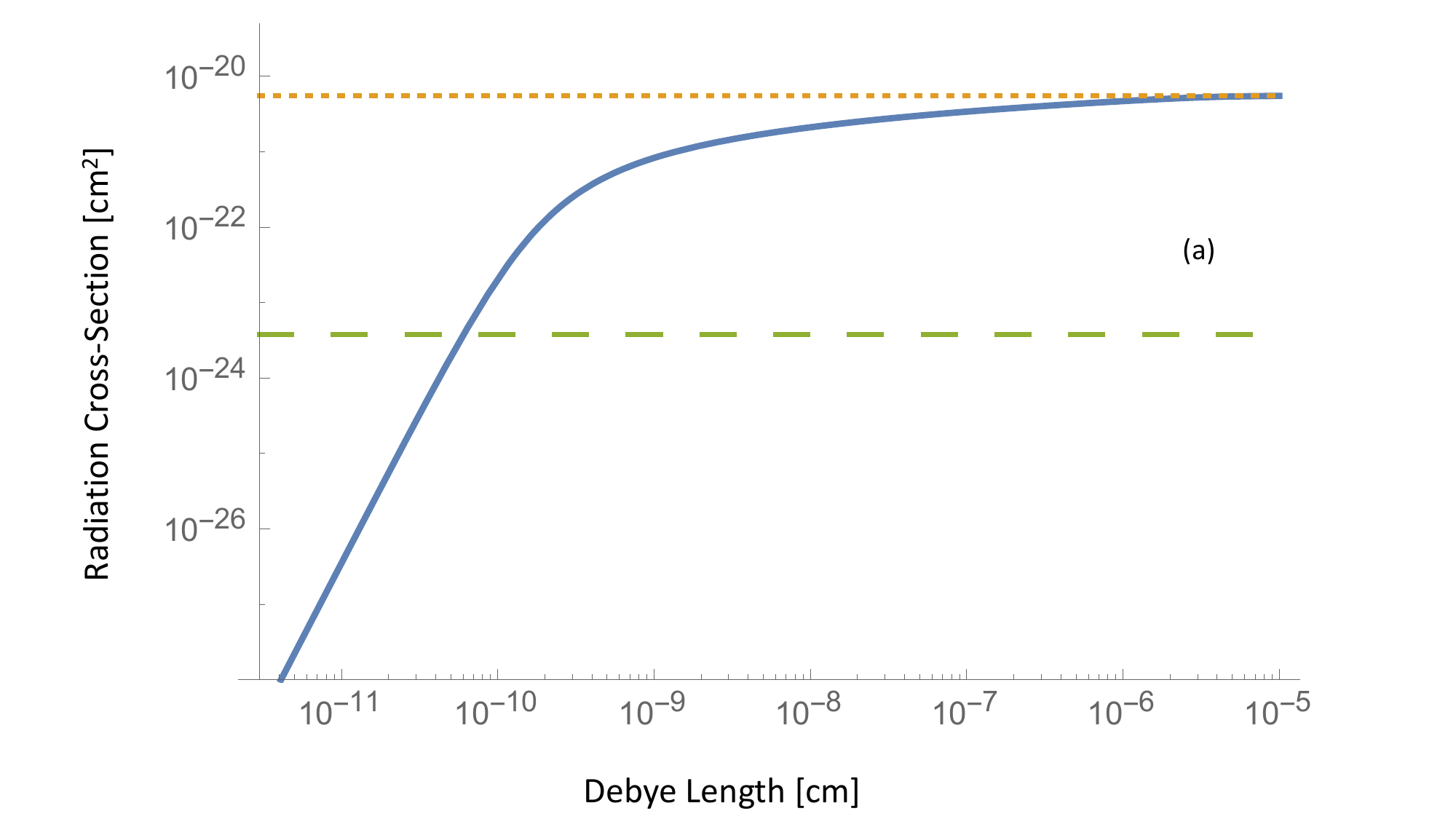} &
\includegraphics[width=3.35in]{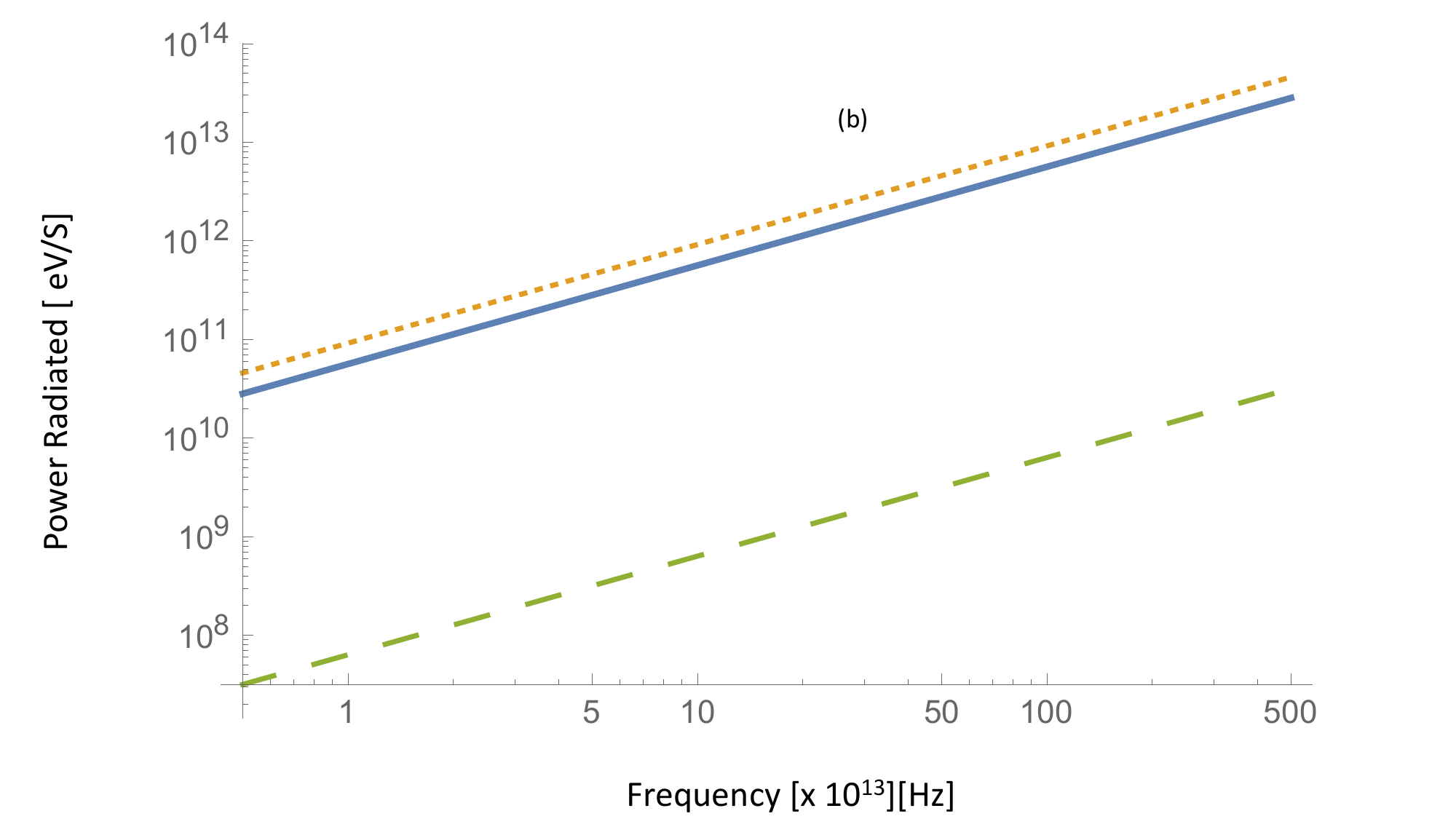}
\end{array}$
\end{center}
\caption{ For a laser wavelength 800 nm at laser intensity $10^{16}$ W/cm$^2$ for copper: (a) The radiation cross-section  is plotted against the Debye length, $\lambda_e$. The dotted line represents a coulomb potential, solid line represents a debye shielding potential and dashed line represents a soft-core potential at potential depth 50 eV. (b) The power of the bremsstrahlung radiation for Debye shielding potential, $P_d(w)$ (Eq. 24), the power of the bremsstrahlung radiation for Coulomb potential, $P_c(w)$ (Eq. 25) and the power of the bremsstrahlung radiation for soft-core potential $P_s(w)$ (Eq. 26) are plotted with respect to frequency. The dotted line represents a coulomb potential, solid line represents a Debye shielding potential at Debye length $\lambda_e = 10^{-7}$ cm and dashed line represents a soft-core potential at potential depth 50 eV.}
\label{fig1_intensity_scaling}
\end{figure}

Fig. 3 shows the plot of the ratio of the radiation cross section via bremsstrahlung using the Debye shielding potential to the radiation cross section via bremsstrahlung using the Coulomb potential (Eq. 20) against the radiated photon energy ($ \hbar \omega $) for a laser wavelength 800 nm at laser intensity $10^{16}$ W/cm$^2$. The dotted and solid lines represent for Tungsten and Lead respectively. Here we see that the radiation cross section via bremsstrahlung using the Debye shielding potential to the radiation cross section via bremsstrahlung using the Coulomb potential increases with increase in radiated photon energy and then becomes saturated. Before saturation Lead has higher ratio of the radiation cross section via bremsstrahlung using the Debye shielding potential to the radiation cross section via bremsstrahlung using the Coulomb potential than that of Tungsten. Here we see that the ratio of the radiation cross section via bremsstrahlung using the Debye shielding potential to the radiation cross section via bremsstrahlung using the Coulomb potential for high Z-targets saturates faster than that of low Z-targets.

\begin{figure}[htbp]
\begin{center}
\includegraphics[width= 12.0cm]{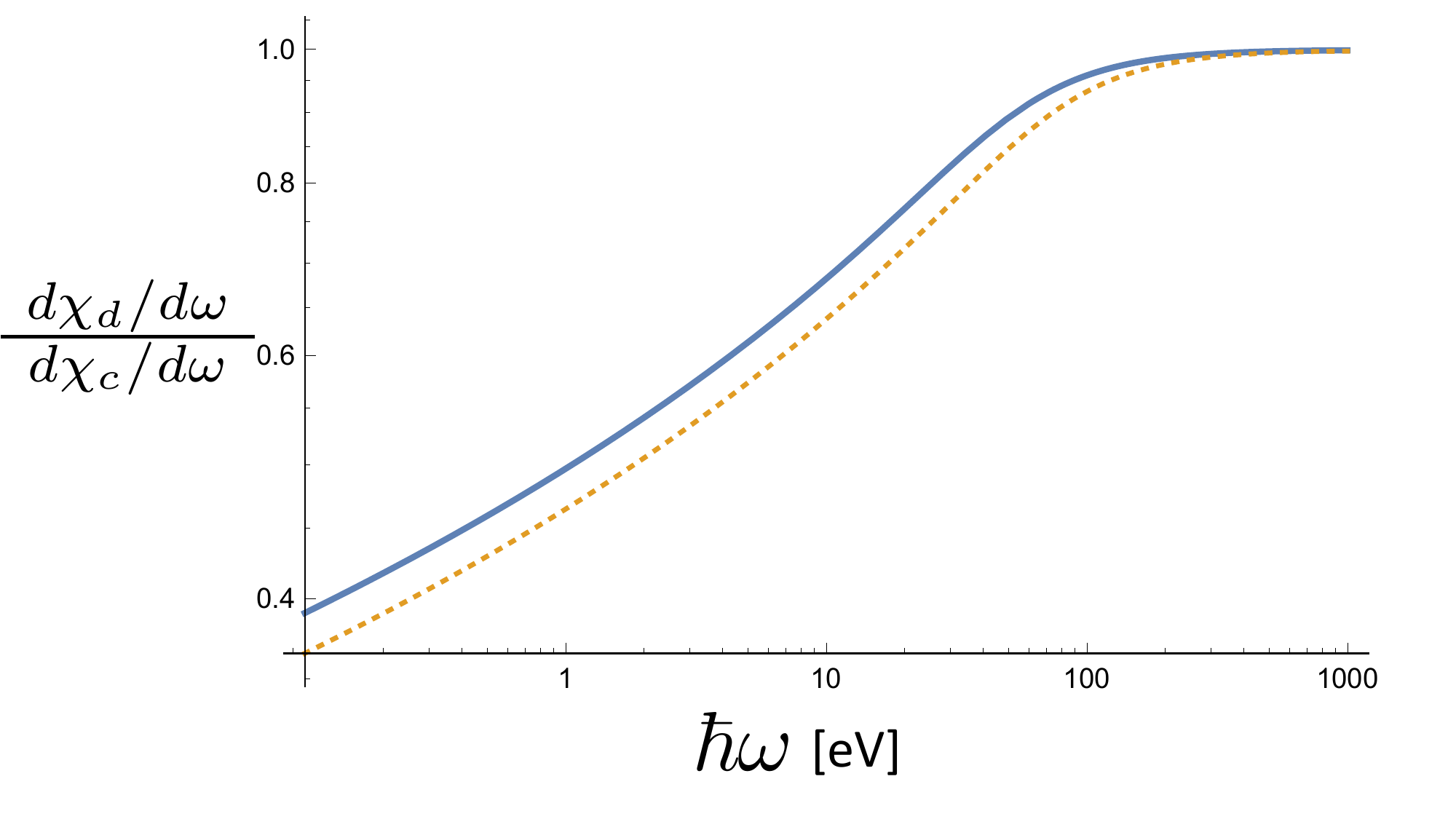}
\caption{The ratio of the radiation cross section via bremsstrahlung using the Debye shielding potential to the radiation cross section via bremsstrahlung using the Coulomb potential (Eq. 20) is plotted against the radiated photon energy ($ \hbar \omega $) for a laser wavelength 800 nm at laser intensity $10^{16}$ W/cm$^2$. The dotted and solid lines represent for Tungsten and Lead respectively}.
\label{fig1_intensity_scaling}
\end{center}
\end{figure}

Fig. 4 shows the plot of the radiation cross-section of the bremsstrahlung radiation with respect to atomic number for a laser wavelength 800 nm at laser intensity $10^{16}$ W/cm$^2$. The radiation cross-section of the bremsstrahlung radiation is plotted against the atomic number for a laser wavelength 800 nm at laser intensity $10^{16}$ W/cm$^2$. The solid,dotted and dashed lines represent for Debye shielding, Coulomb and soft-core potentials respectively. Here we see that values of the radiation cross-section of the bremsstrahlung radiation for all cases are very close with respect to atomic number of atoms. As atomic number increaser radiation cross-section for all potentials increases.

\begin{figure}[htbp]
\begin{center}
\includegraphics[width= 12.0cm]{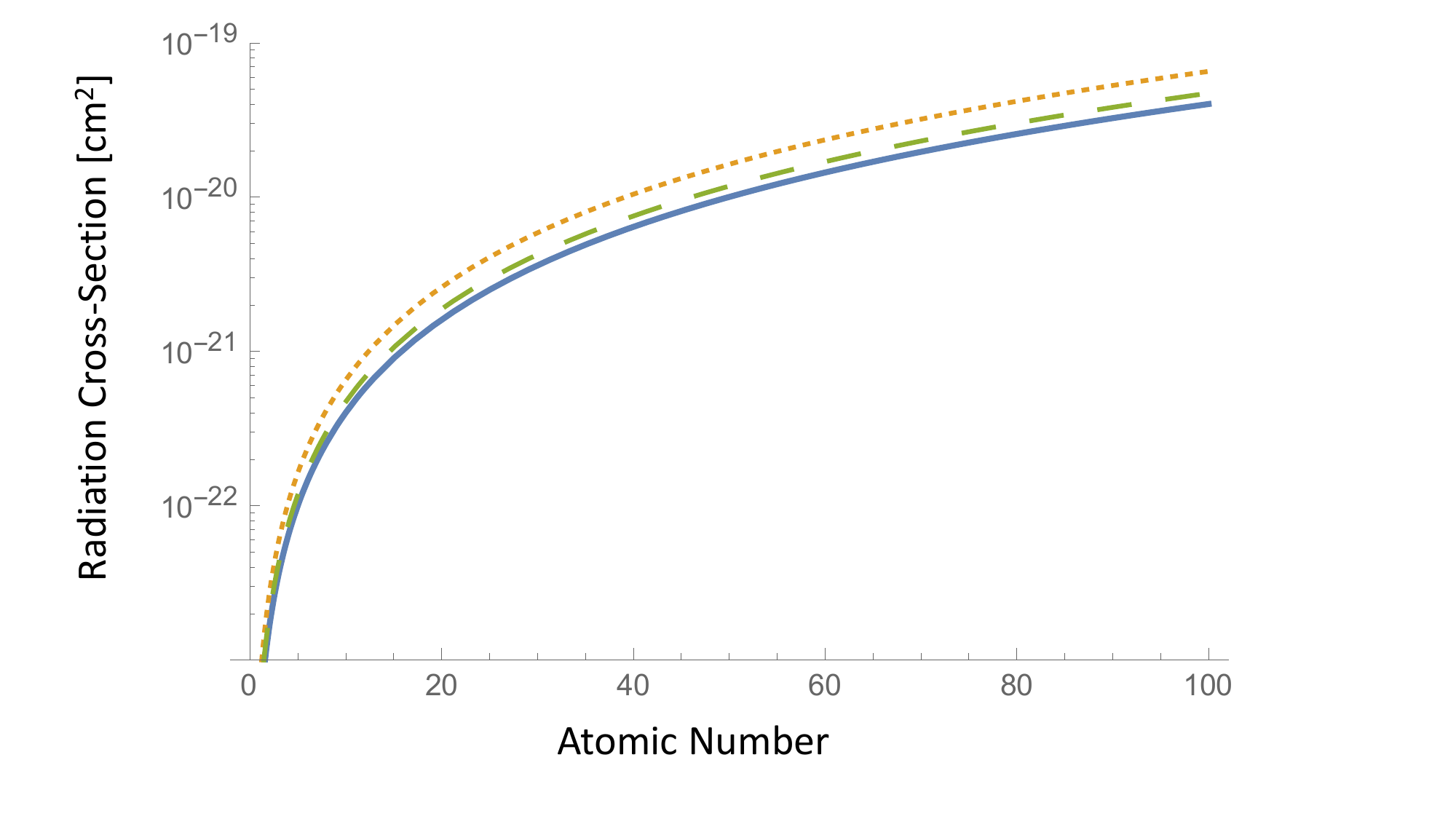}
\caption{The radiation cross-section of the bremsstrahlung radiation is plotted against the atomic number for a laser wavelength 800 nm at laser intensity $10^{16}$ W/cm$^2$. The solid,dotted and dashed lines represent for Debye shielding, Coulomb and soft-core potentials respectively}.
\label{fig1_intensity_scaling}
\end{center}
\end{figure}

Fig. 5 shows the relativistic case with relativistic limit (Eq. 27 and Eq. 28) for a laser wavelength 800 nm at laser intensity $2 \times 10^{18}$ W/cm$^2$ for copper. At laser intensity $2 \times 10^{18}$ W/cm$^2$ electron becomes relativistic (speed of electron is very close to speed of light). Fig. 5(a) shows the radiation cross-section  is plotted against the Debye length, $\lambda_e$. The dotted line represents a coulomb potential, solid line represents a debye shielding potential and dashed line represents a soft-core potential at potential depth 50 eV. Fig. 5(a) shows that the radiation cross-section for debye shielding potential increases rapidly with increases in potential depth up to certain value and then quickly becomes saturated (almost). 5(b) shows the power of the bremsstrahlung radiation with relativistic limit for Debye shielding potential, for Coulomb potential and for soft-core potential are plotted with respect to frequency. The dotted line represents a coulomb potential, solid line represents a Debye shielding potential at Debye length $\lambda_e = 10^{-7}$ cm and dashed line represents a soft-core potential at potential depth 50 eV. At 50 eV of potential depth, the value of power radiated via Bremsstrahlung for soft-core potential is less than that of coulomb potential and Debye-shielding potential at Debye length $\lambda_e = 10^{-7}$ cm. For copper, at frequency $10^{14}$ Hz, power radiated via Bremsstrahlung for Debye shielding potential is $4.5 \times 10^{9}$ eV/S and that of coulomb potential is $7.8 \times 10^{9}$ eV/S and that of soft-core potential is $5.27 \times 10^{6}$ eV/S

\begin{figure}[htbp]
\begin{center}$
\begin{array}{cc}
\includegraphics[width=3.35in]{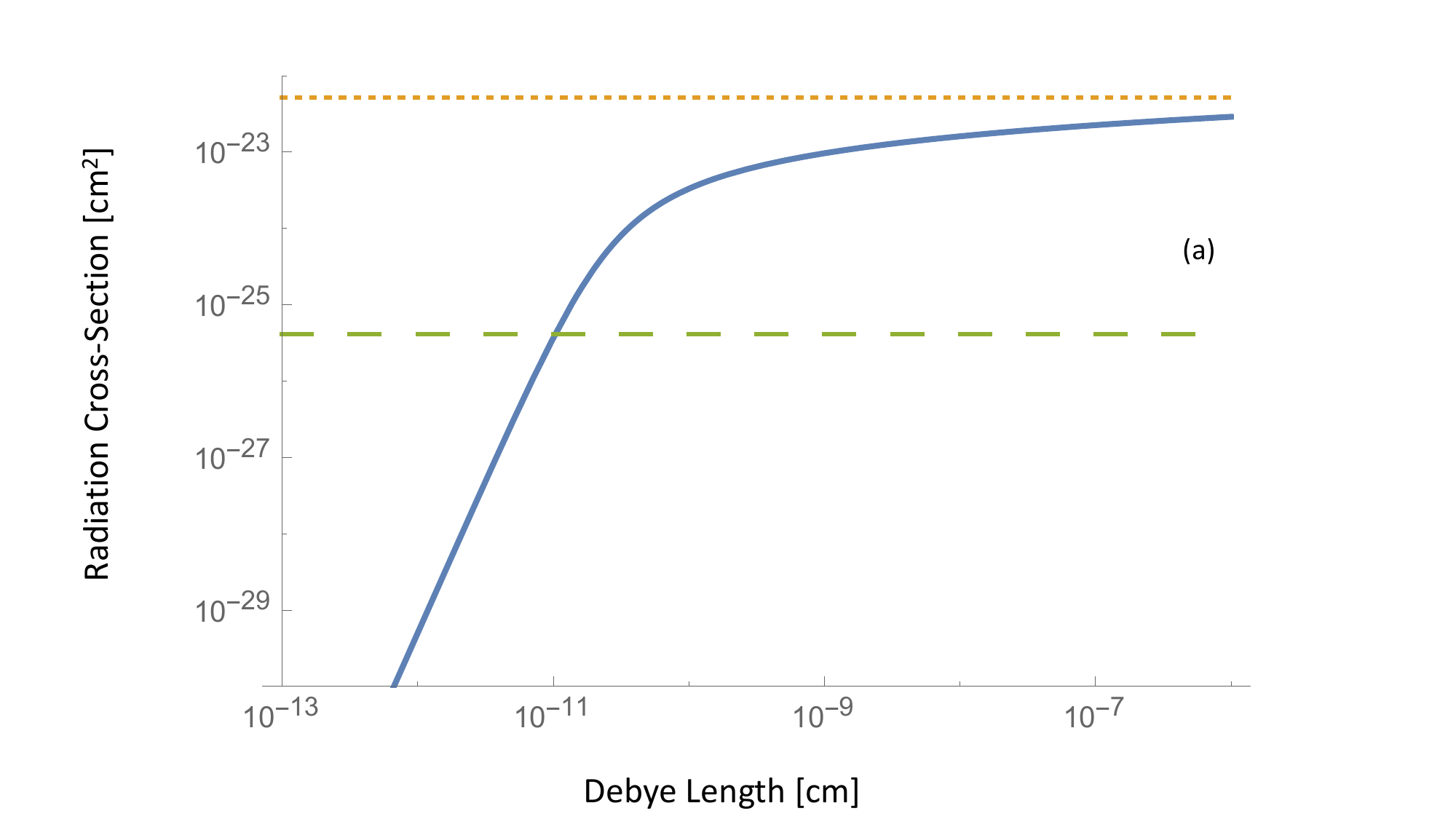} &
\includegraphics[width=3.35in]{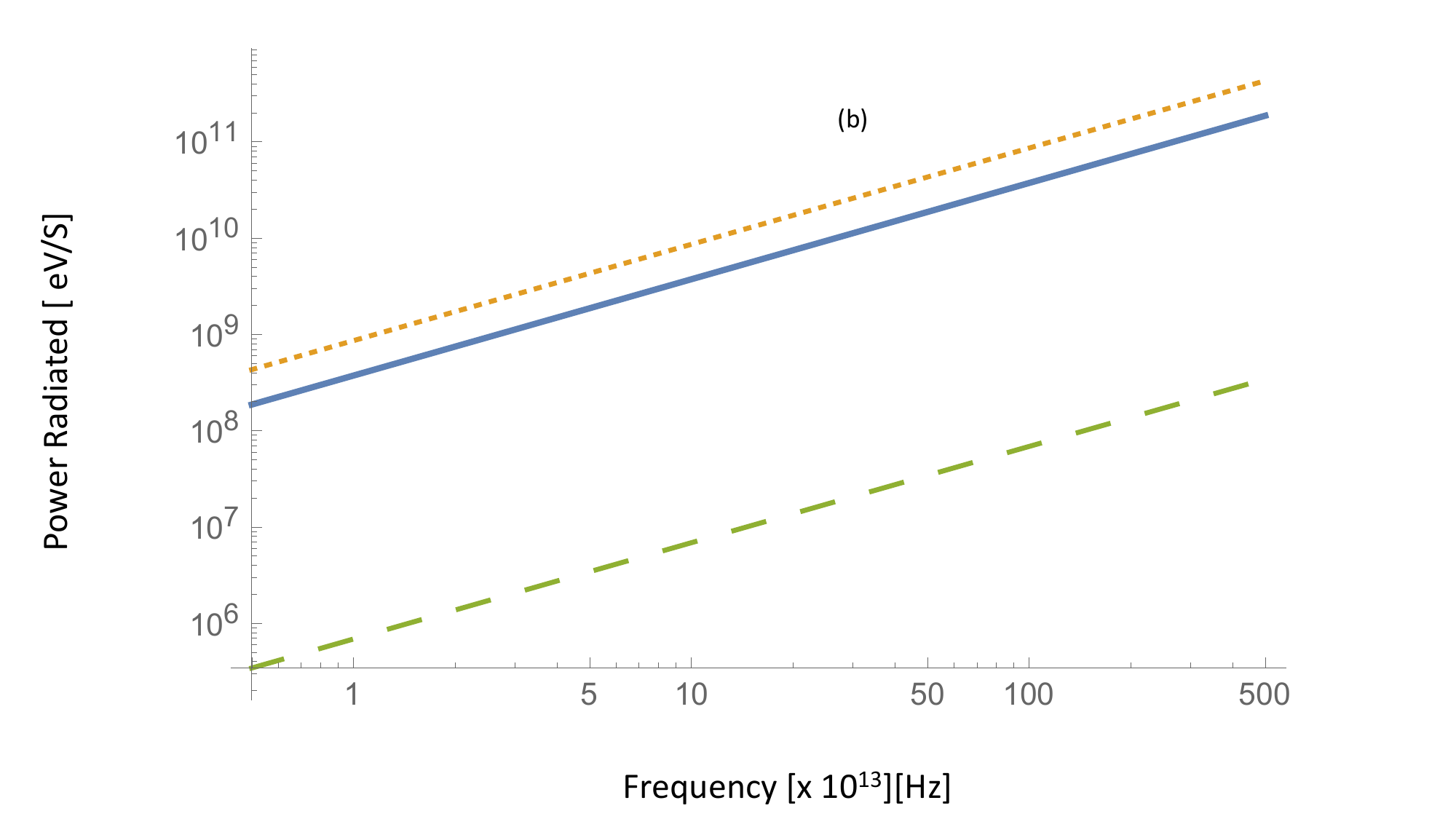}
\end{array}$
\end{center}
\caption{ For a laser wavelength 800 nm at laser intensity $2 \times 10^{18}$ W/cm$^2$ for copper with relativistic limit (Eq. 27 and Eq. 28): (a) The radiation cross-section  is plotted against the Debye length, $\lambda_e$. The dotted line represents a coulomb potential, solid line represents a debye shielding potential and dashed line represents a soft-core potential at potential depth 50 eV. (b) The power of the bremsstrahlung radiation with relativistic limit for Debye shielding potential, for Coulomb potential and for soft-core potential are plotted with respect to frequency. The dotted line represents a coulomb potential, solid line represents a Debye shielding potential at Debye length $\lambda_e = 10^{-7}$ cm and dashed line represents a soft-core potential at potential depth 50 eV.}
\label{fig1_intensity_scaling}
\end{figure}

\begin{center}
{\bfseries  V.  CONCLUSIONS}
\end{center}
In conclusion, the effect of a Debye screening model for the electrostatic potential of particles in laser-matter interaction calculations which include bremsstrahlung radiation was studied and compared with the effect of a pure Coulomb potential and soft-core potential using scattering theory. A new scaling for the radiation cross-section and radiation power via bremsstrahlung are derived. Laser light of wavelength 800 nm and laser intensity $10^{16}$ W/cm$^2$ and $2 \times 10^{18}$ W/cm$^2$ incident on the copper, lead and tungsten targets. Energetic electron produced in this process interacts with ions with Debye shielding potential, pure Coulomb potential and soft-core potential and emit bremsstrahlung radiation. The radiation cross-section increases rapidly with an increase in the Debye length for Debye shielding potential and then becomes (mostly) saturated. Radiation power for all cases increases with increase in frequency. As atomic number increaser radiation cross-section for all potentials increases. The ratio of the radiation cross section via bremsstrahlung using the Debye shielding potential to the radiation cross section via bremsstrahlung using the Coulomb potential for high Z-targets saturates faster than that of low Z-targets.
\begin{center}
{\bfseries    ACKNOWLEDGMENTS}
\end{center}

This work was supported by  Benedict College research funding.

\end{document}